\documentclass[journal]{IEEEtran}
\usepackage{amsmath,amsfonts,mathtools}
\usepackage{tikz-cd}
\newcommand{\Mod}[1]{\ (\mathrm{mod}\ #1)}

\usepackage{algorithm}
\usepackage{booktabs}
\usepackage{longtable}
\usepackage{algpseudocode}
\usepackage{array}
\usepackage{amssymb}
\usepackage{enumitem}
\usepackage{pdfpages}
\usepackage[noadjust]{cite}
\usepackage[caption=false,font=normalsize,labelfont=sf,textfont=sf]{subfig}
\usepackage{textcomp}
\usepackage{url}
\usepackage{latexsym}
\usepackage{verbatim}
\usepackage{graphicx}
\usepackage{extarrows}
\usepackage{cite}
\usepackage{tikz}
\usepackage{graphicx}
\usepackage{float}
\usepackage{framed}
\usepackage[hang,flushmargin]{footmisc}
\usepackage{amsthm}
\usepackage{orcidlink}
\newtheorem{theorem}{Theorem}

\newtheorem{corollary}[theorem]{Corollary}
\newtheorem{lemma}[theorem]{Lemma}

\newtheorem{example}{Example}
\DeclareMathOperator{\im}{Im}

\DeclareMathOperator{\re}{Re}
\DeclareMathOperator{\argmin}{argmin}

\def\N{\mathbb{N}}
\def\Z{\mathbb{Z}}
\def\Q{\mathbb{Q}}

\def\R{\mathbb{R}}
\def\C{\mathbb{C}}

\newcommand{\overbar}[1]{\mkern 1.5mu\overline{\mkern-1.5mu#1\mkern-1.5mu}\mkern 1.5mu}
\allowdisplaybreaks

\begin{document}

\title{On Signal Constellations over Imaginary Quadratic Euclidean Domains}
\author{Abdul Hadi${}^{\orcidlink{0000-0001-6536-9894}}$, Uha Isnaini${}^{\orcidlink{0000-0002-5313-813X}}$, Indah Emilia Wijayanti${}^{\orcidlink{0000-0003-0390-8682}}$, and Martianus Frederic Ezerman${}^{\orcidlink{0000-0002-5851-2717}}$, \IEEEmembership{Senior Member, IEEE}
\thanks{Abdul Hadi is with the Department of Mathematics, Universitas Riau, Tampan, Pekanbaru, 28293, Indonesia, email: abdulhadi@lecturer.unri.ac.id.}
\thanks{Uha Isnaini, and Indah Emilia Wijayanti are with the Department of Mathematics, Universitas Gadjah Mada, Sekip Utara BLS 21, Yogyakarta, 55281, Indonesia, email: isnainiuha@ugm.ac.id; ind\_wijayanti@ugm.ac.id.}
\thanks{Martianus Frederic Ezerman is with the School of Physical and Mathematical Sciences, Nanyang Technological University, 21 Nanyang Link, Singapore 637371, Singapore, and PQStation, 10 Ubi Crescent \#06-85c, Singapore 408564, Singapore, email: fredezerman@ntu.edu.sg.}
\thanks{}
}

\markboth{}
{Hadi \MakeLowercase{\textit{et al.}}: On Signal Constellations over Imaginary Quadratic Euclidean Domains}


\maketitle

\begin{abstract}
We propose general constructions of signal constellations over the five imaginary quadratic Euclidean domains (IQEDs). The approach allows us to divide a signal constellation into equal-sized subsets, each of which can then be encoded differently. This route is not feasible over a finite field of prime cardinality $p$, whose structure prevents nontrivial signal partitioning. Application to a quadratic finite field $\mathbb{F}_{p^2}$ is also ineffective because the partitioning does not increase the minimum distance.

In this work, we partition a quotient ring of an IQED into its additive subgroups. This ensures that each subgroup has a larger minimum Euclidean distance than the original set. The resulting technique facilitates multilevel coding and enhances signal constellation efficiency. It enables switching among signal constellations over quotient rings of the five IQEDs, provided that the quotient rings have the same cardinality, while preserving their group or ring structures.
\end{abstract}


\section{Introduction}

\IEEEPARstart{A}{lgebraic} structures provide a natural framework for designing signal constellations and the codes defined over them. In two dimensions, the Gaussian integers and Eisenstein integers are particularly familiar. Their embeddings in the complex plane give, respectively, square and triangular lattices. Constellations over Gaussian integers have been investigated in \cite{Huber1994,Freudenberger2013,Bouyuklieva2013,Freudenberger2014}, while Eisenstein-integer constructions appear in \cite{Huber1994a,Hadi2025,Hadi2025a}. More generally, prime-cardinality constellations over the five imaginary quadratic Euclidean domains were considered in \cite{NobregaNeto2001}. These constructions illustrate the interplay between the geometry of a signal alphabet and the algebra needed to define and decode codes over that alphabet.

Let $K=\mathbb{Q}(\sqrt{d})$, where $d\in\{-1,-2,-3,-7,-11\}$, and let $\mathcal{O}_K$ denote its ring of integers. These are precisely the five imaginary quadratic rings of integers that are Euclidean with respect to the absolute field norm. We refer to them here as \emph{imaginary quadratic Euclidean domains} (IQEDs). Background on quadratic integer rings can be found in \cite{Hardy1979}. Writing $i=\sqrt{-1}$, the cases $d=-1$ and $d=-3$ yield the Gaussian integers $\mathbb{Z}[i]$ and the Eisenstein integers $\mathbb{Z}[(-1+\sqrt{3}i)/2]$, respectively. The case $d=-7$ gives $\mathbb{Z}[(-1+\sqrt{7}i)/2]$, often called the ring of Kleinian integers. Each $\mathcal{O}_K$ is both a ring and a rank-two $\mathbb{Z}$-lattice in $\mathbb{C}$.

The Gaussian and Eisenstein lattices are distinguished geometrically. The former is square, as in conventional quadrature amplitude modulation (QAM), whereas the latter is triangular and realizes the densest lattice packing in the plane. At equal fundamental-region area, the triangular lattice has a minimum-distance-squared advantage of $10\log_{10}(2/\sqrt{3})\approx 0.62$ dB over the square lattice. This packing comparison should not be confused with shaping gains. The performance of particular finite constellations must be evaluated using their minimum distance, average energy, and channel model. The other three IQED lattices do not attain the optimal planar lattice-packing density, but their rings retain a useful algebraic feature: Euclidean division. This facilitates arithmetic and the construction of quotient-ring alphabets, although optimal decoding of a general lattice code requires further analysis.

The coding potential of these rings extends beyond their planar geometry. Algebraic constellations have been studied in spatial modulation and multiple-input multiple-output (MIMO) communication \cite{Freudenberger2017,Simha2017,Rohweder2020,Rohweder2022PhD}. Related investigations include lattice reduction over imaginary quadratic fields \cite{Lyu2020} and algorithms for complex and quaternionic lattices \cite{Stern2022}. Applications involving physical-layer computation and network coding provide further motivation \cite{Vazquez2014,Vazquez2014a,Hayashi2021,Long2024,Razavikia2024}. More broadly, nested algebraic lattices and multilevel constructions are relevant to coding and quantization over additive white Gaussian noise (AWGN) channels \cite{Sadeghi2024}. Higher-dimensional constellations, including constructions motivated by optical communication, have also been explored \cite{Guezeltepe2013,Rohweder2021}. For broader context on constellation design, see \cite{Barrueco2021}. 

In this paper, we deliberately focus on \emph{two-dimensional} constellations obtained from IQEDs. A central design tool is \emph{set partitioning}: a finite signal constellation is divided into subsets, ideally with minimum squared Euclidean distances larger than that of the parent constellation. Such partitions can be organized into levels and combined with component codes in multilevel coding and multistage decoding. For this purpose, algebraic partitions are especially attractive, since additive subgroups and their cosets provide a systematic way to describe the levels and their labels. The distance properties must nevertheless be verified for the chosen complex representatives. Set partitioning and multilevel coding over Gaussian-integer quotient rings have been investigated in \cite{Freudenberger2013,Freudenberger2014}, and we previously studied related constructions over Eisenstein integers in \cite{Hadi2025a}.

Existing results leave room for a unified treatment across all five IQEDs, particularly for quotient rings whose defining elements are not restricted to the prime-cardinality cases. A group of prime order has no nontrivial proper subgroup, so subgroup-based multilevel partitioning of a prime-cardinality alphabet cannot have an intermediate additive-subgroup level. This observation does not rule out set partitions that are not induced by subgroups. For larger alphabets, however, the existence of subgroups alone does not ensure a useful increase in Euclidean distance. The choice of complex representatives and the geometry of the induced subsets are decisive. This motivates studying the ring structure, the representative system, and the additive subgroup structure together rather than treating constellation geometry and algebraic coding separately.

Our starting point is a finite quotient ring $\mathcal{O}_K/\langle\alpha\rangle$, where $0\ne\alpha\in\mathcal{O}_K$. Although $\mathcal{O}_K$ is a rank-two lattice as an additive group, we work with its \emph{quotient ring}, thereby retaining multiplication as well as addition. In particular, quotient-ring elements can serve as symbols of linear codes, with the usual coordinatewise operations and dot products defined over the ring. To turn these abstract symbols into transmitted complex signals, one must choose a representative of each residue class. Different representative systems can yield different constellation geometries, even though the underlying quotient ring is unchanged. We therefore study representative systems and their conversion, characterize the primitive elements needed for the constructions, and develop set partitions from additive subgroups.

\medskip
\noindent\textbf{Our contributions.}
\begin{enumerate}
\item \emph{Representative systems and constellation construction.} We develop two related representative systems for quotient rings of IQEDs, extending the Eisenstein-integer treatment in \cite{Hadi2025a}. Theorem \ref{classequivringfaciqed} and Algorithm \ref{algcrs} construct representatives with nonnegative coordinates relative to a chosen integral basis. A modulo-based reduction then selects representatives of small norm within their respective residue classes for use as a signal constellation. 

What about the cases where ties occur? A consistent selection rule is needed. Our proposed conversion also provides a way to recover the original coordinate representatives. This framework extends earlier physical-layer alphabet constructions for split-prime cardinalities \cite{Vazquez2014,Vazquez2014a} and allows constellations associated with quotient rings of equal cardinality to be compared across the five IQEDs.

\item \emph{Primitive elements and finite-ring descriptions.} In Theorem \ref{jhjpsikuiqed}, we establish a necessary and sufficient criterion for a quadratic integer to be primitive and use it to describe the construction of primitive elements from appropriate prime factors. Writing $\mathcal{O}_K=\mathbb{Z}[\omega]$ and $\alpha=a+b\omega$, primitivity in the sense $\gcd(a,b)=1$ is equivalent to the additive group of $\mathcal{O}_K/\langle\alpha\rangle$ being cyclic. In this case, the natural map from $\mathbb{Z}$ induces a ring isomorphism $\mathbb{Z}/N(\alpha)\mathbb{Z}\cong\mathcal{O}_K/\langle\alpha\rangle$, where $N(\alpha)=\alpha \, \overline{\alpha}$ is the positive absolute norm. The theorem also addresses the construction of primitive elements from suitable prime factors. The precise factorization restrictions are stated with the result.

\item \emph{Distance-increasing set partitioning.} We construct partitions of IQED quotient-ring constellations using additive subgroups, treating separately the cases in which the defining quadratic integer is primitive or nonprimitive. We identify the conditions under which the resulting subsets have minimum squared Euclidean distance strictly larger than that of the parent constellation. This improvement is a property to be established for the specified construction, not a consequence of subgroup membership alone. It unifies and extends the Gaussian- and Eisenstein-integer settings studied in \cite{Freudenberger2013,Freudenberger2014,Hadi2025a} and goes beyond the prime-cardinality IQED constellations of \cite{NobregaNeto2001}.
\end{enumerate}

The remainder of the paper is organized as follows. Section \ref{sec:two} recalls the required properties of IQEDs and establishes preliminary results. Section \ref{sec:three} develops quotient-ring representative systems and their interpretation as signal constellations and code alphabets. Section \ref{sec:four} presents the additive-subgroup set-partitioning constructions. Section \ref{sec:conclu} concludes the paper. Proofs of selected results are deferred to the appendices.

\section{Quadratic Fields}\label{sec:two}

This section discusses known properties of IQEDs and presents new results. For background knowledge on algebraic number theory, the reader is referred to \cite{Marcus2018}.

A \emph{quadratic field} is a field of the form
\[
\Q[\sqrt{d}]=\{a+b\sqrt{d} \, : \, a,b\in \Q\}
\]
for some square-free integer $ d \notin \{0, 1\}$. We call $K:=\Q[\sqrt{d}]$ an \emph{imaginary quadratic field} if $ d<0 $ and a \emph{real quadratic field} if $ d>0$.

\emph{The conjugate} of $\alpha=a+b\sqrt{d}\in \Q[\sqrt{d}]$ is 
\[
\overline{\alpha}=\overline{a+b\sqrt{d}}=a-b\sqrt{d}.
\]
The \emph{norm} of $\alpha$ is 
\[ 
N_{\xi}(\alpha)=\alpha \, \overline{\alpha}=a^{2}-db^{2}.
\]
Let $ d \notin \{0, 1\} $ be a square-free integer. The \emph{ring of integers} of a quadratic field $ K=\Q[\sqrt{d}]$ is 
\[\mathcal{O}_{K}=\Z[\xi]=\{a+b\,\xi\,:\,a,b\in\Z\},\] with
\begin{equation*}
\xi=
\begin{cases} 
\sqrt{d},& \mbox{if } d\equiv 2 \mbox{ or } 3\Mod{4},\\[0.5em]
 \dfrac{-1+\sqrt{d}}{2},& \mbox{if } d \equiv 1 \Mod{4}.
\end{cases}
\end{equation*}
An element $\alpha$ in $\Z[\xi]$ is a \emph{quadratic integer}.
Green and Jing in \cite{Greene2024} provided the following classification of the factor ring of the ring of integers $\mathcal{O}_{K}$ of any quadratic number field $K=\Q(\sqrt{d})$, with $\mathcal{O}_{K}$ being a principal ideal domain.
\begin{theorem}[\cite{Greene2024}]\label{isomenkripeiqed}
If $n\in\N$, then 
\begin{equation}\label{isomn}
    \Z[\xi]/\langle n\rangle\cong \Z_{n}[\xi].
\end{equation}
If $\gcd(a,b)=1$, then 
\begin{equation}\label{isomprimitive}
\Z[\xi]/\langle a+b \, \xi\rangle \cong \Z_{|N_{\xi}(a+b \, \xi)|}\mbox{, with}
\end{equation} 
\begin{equation}\label{norm}
N_{\xi}(a+b \, \xi)=
\begin{cases}
a^2-db^2\mbox{, when } d \equiv 2 \mbox{ or } 3\Mod{4},\\[0.5em]
a^2-ab+\dfrac{1-d}{4} \, b^2 \mbox{, when } d\equiv 1\Mod{4}.
\end{cases}
\end{equation}
\end{theorem}

Theorem \ref{isomenkripeiqed} implies the existence of a bijection between 
\[
[x+y \, \xi]_{n} \in \Z[\xi]/\langle n\rangle \mbox{ and }[x]_{n}+[y]_{n} \, \xi \in \Z_{n}[\xi]
\]
as well as between 
\[
[x]_{\eta} \in \Z[\xi]/\langle \eta\rangle \mbox{ and } [x]_{|N_{\xi}(\eta)|} \in \Z_{|N_{\xi}(\eta)|}.
\]

We now describe the prime ideals in a quadratic number ring and how they arise from the rational primes in $\Z$.

Let $p$ be a rational prime and let $\mathcal{O}_{K}$ be a quadratic number ring. We say that $p$ \emph{ramifies} in $\mathcal{O}_{K}$ if $\langle p\rangle=\mathfrak{p}^{2}$ for some prime ideal $\mathfrak{p}\in \mathcal{O}_{K}$. We say that $p$ \emph{splits} in $\mathcal{O}_{K}$ if $\langle p\rangle=\mathfrak{p}\, \overbar{\mathfrak{p}}$ for distinct prime ideals $\mathfrak{p},\overbar{\mathfrak{p}}\in \mathcal{O}_{K}$. We say that $p$ \emph{is inert} in $\mathcal{O}_{K}$ if $\langle p\rangle$ is a prime ideal in $ \mathcal{O}_{K}$. The resulting prime ideals are said to \emph{lie above} $p$.

\begin{theorem}[\cite{Marcus2018}]
Let $d\notin \{0,1\}$ be a square-free integer. If $K$ is the quadratic field $\Q(\sqrt{d})$, then its discriminant is 
\begin{align}\label{discriqed}
\Delta_K  = 
\begin{cases}
	4d,  &  \mbox{if } d \equiv 2 \mbox{ or } 3 \mod 4,\\
	d, & \mbox{if } d\equiv 1 \mod 4.
\end{cases}
\end{align}

\end{theorem}
\begin{theorem}[\cite{Marcus2018}]\label{characterization}
Let $p$ be a rational prime. Given a quadratic field $K$ with discriminant $\Delta_{K}$ and letting $\left(\tfrac{\Delta_{K}}{p}\right)$ denote the Kronecker symbol modulo $p$, we have the following characterization.
\begin{enumerate}
	\item $\left(\tfrac{\Delta_{K}}{p}\right)=0$ if and only if $p$ ramifies in $\mathcal{O}_{K}$,
	\item $\left(\tfrac{\Delta_{K}}{p}\right)=1$ if and only if $p$ splits in $\mathcal{O}_{K}$,
	\item $\left(\tfrac{\Delta_{K}}{p}\right)=-1$ if and only if $p$ remains inert in $\mathcal{O}_{K}$.
\end{enumerate}
The Kronecker symbol modulo $p$ can be efficiently computed. 
\end{theorem}

\subsection{Imaginary Quadratic Euclidean Domains}

Recalling $i=\sqrt{-1}$, we focus on the ring $\Z[\xi]$ for 
\begin{align*}
\xi_{1} &=i, & \xi_{2}&=\sqrt{2}i, & \xi_{3} &= 
\dfrac{-1+\sqrt{3}i}{2},\\
\xi_{7}&=\dfrac{-1+\sqrt{7}i}{2}, & \xi_{11}& = 
\dfrac{-1+\sqrt{11}i}{2}. && 
\end{align*}
For $\xi\in \{\xi_{1},\,\xi_{2},\,\xi_{3},\,\xi_{7},\,\xi_{11}\}$, addition and multiplication on $\Z[\xi]$ are defined, respectively, by the rules
\begin{equation}\label{addoperiqed}
(a+b \, \xi)+(c+d \, \xi)=(a+b)+(c+d)\xi
\end{equation}
and
\begin{equation}\label{multoperiqed}
(a+b \, \xi)(c+d \, \xi)=A+B\xi\mbox{, where}
\end{equation} 
\[
\renewcommand{\arraystretch}{1.1}
\begin{tabular}{ c | c | c }
\toprule
$\xi$ & $A$ & $B$ \\ 
\midrule
$\xi_1$ & $ac-bd$ & $ad+bc$ \\ 
$\xi_2$ & $ac-2bd$ & $ad+bc$ \\ 
$\xi_3$ & $ac-bd$ & $ad+bc-bd$ \\ 
$\xi_7$ & $ac-2bd$ & $ad+bc-bd$ \\ 
$\xi_{11}$ & $ac-3bd$ & $ad+bc-bd$\\
\bottomrule
\end{tabular}.
\]
The \emph{conjugate} $\bar{\alpha}$ and the \emph{norm} $N_{\xi}(\alpha)$ of $\alpha=a+b \, \xi\in\Z[\xi]$ depend on $\xi$ and $d$ according to the assignment 
\begin{equation}\label{conj}
\renewcommand{\arraystretch}{1.4}
\begin{tabular}{ c | c | c | c }
\toprule
$\xi$ & $\bar{\alpha}$ & $d$ & $N_{\xi}(\alpha) = \alpha \, \bar{\alpha}$ \\ 
\midrule
$\xi_1$ & $a-b \xi$ & $-1$ & $a^{2}-db^{2}$ \\ 
$\xi_2$ & $a-b \xi$ & $-2$ & $a^{2}-db^{2}$ \\ 
$\xi_3$ & $(a-b)-b\xi$ & $-3$ & $a^{2}-ab+ \tfrac{1-d}{4} \, b^{2}$ \\ 
$\xi_7$ & $(a-b)-b\xi$ & $-7$ & $a^{2}-ab+ \tfrac{1-d}{4} \, b^{2}$ \\ 
$\xi_{11}$ & $(a-b)-b\xi$ & $-11$ & $a^{2}-ab+ \tfrac{1-d}{4} \, b^{2}$\\
\bottomrule
\end{tabular}
\end{equation}

The norm is a multiplicative function, that is, 
\begin{equation*}
N_{\xi}(\alpha \, \theta)=N_{\xi}(\alpha) \, N_{\xi}(\theta) \mbox{ for all } \alpha,\theta\in \Z[\xi].
\end{equation*}

Division algorithm works in $\mathbb{Z}[\xi]$. For every $\alpha$ and $\eta \neq 0$ in $\mathbb{Z}[\xi]$, there exist a quotient $\theta$ and a remainder $\delta$ in $\mathbb{Z}[\xi]$ such that 
\[
\alpha=\theta \, \eta + \delta \mbox{ with } 
N_{\xi}(\delta )<N_{\xi}(\eta ).
\]
Hence, $\mathbb{Z}[\xi]$ is a Euclidean Domain (ED), a Principal Ideal Domain (PID), and a Unique Factorization Domain (UFD).

Given $\alpha ,\eta \in \mathbb{Z}[\xi ]$, we say that a nonzero $\eta $ \emph{divides} $\alpha$, denoted by $\eta \mid \alpha $, if there is $\theta \in \mathbb{Z}[\xi ]$ such that $\alpha =\theta \, \eta$. An $\alpha \in \mathbb{Z}[\xi]$ is a \emph{unit} if $\alpha \, \theta =1$ for some $\theta \in \mathbb{Z}[\xi]$. A unit has a multiplicative inverse in $\mathbb{Z}[\xi]$. In fact, an $\alpha \in \Z[\xi]$ is a unit if and only if $N_{\xi}(\alpha)=1$. We say that $\alpha$ and $\eta$ are \emph{associates}, denoted by $\alpha \thicksim \eta$, if $ \alpha=\theta \, \eta$ for some unit $\theta \in \mathbb{Z}[\xi]$.

The set of all units in $\Z[\xi]$ is
\begin{equation*}
(\Z[\xi])^{\ast}=\begin{cases}
\{\pm1,\pm \xi_{1}\}, &\mbox{if } \xi=\xi_{1},\\[0.3em]
\{\pm 1,\pm \xi_{3},\pm(1+\xi_{3})\}, &\mbox{if } \xi=\xi_{3},\\[0.3em]
\{\pm1\}, &\mbox{if } \xi\in\{\xi_{2},\,\xi_{7},\,\xi_{11}\}.
\end{cases}
\end{equation*}

By \eqref{discriqed}, we have 
\[
\Delta_K  = 
\begin{cases}
	4d,  &  \mbox{if } d\in\{-1,-2\} \mbox{ and}\\
	d, &  \mbox{if } d\in\{-3,-7,-11\}.
\end{cases}
\]
We summarize the characterization of ramified, split, or inert primes in $\Z[\xi]$ based on Theorem~\ref{characterization} in Table \ref{tab:characterization}.

\begin{table}[h]
\caption{Characterization on when a prime $p$ ramifies, splits,
or is inert in $\Z[\xi]$ based on $d$ according to
Theorem~\ref{characterization}.}
\label{tab:characterization}
\renewcommand{\arraystretch}{1.3}
\centering
\begin{tabular}{c | c | l | l}
\toprule
$d$ & $p$ ramifies & $p$ splits & $p$ is inert\\
\midrule
$-1$ & $2$ & $\equiv 1 \Mod{4}$
           & $\equiv 3 \Mod{4}$ \\
$-2$ & $2$ & $\equiv 1,\,3 \Mod{8}$
           & $\equiv 5,\,7 \Mod{8}$ \\
$-3$ & $3$ & $\equiv 1 \Mod{3}$
           & $\equiv 2 \Mod{3}$ \\
$-7$ & $7$ & $\equiv 1,\,2,\,4$ & $\equiv 3,\,5,\,6$\\
& & \quad $\Mod{7}$ & \quad $\Mod{7}$ \\
$-11$ & $11$ & $\equiv 1,\,3,\,4,\,5,\,9$ & $\equiv 2,\,6,\,7,\,8,\,10$\\
& & \quad $\Mod{11}$ & \quad $\Mod{11}$ \\
\bottomrule
\end{tabular}
\end{table}

A quadratic integer $\alpha=a+b \, \xi$ is a \emph{primitive} if $\gcd(a,b)=1$. An $\alpha$ in $\Z[\xi]$ is a \emph{prime element} if whenever we have $\alpha \mid \theta \, \eta$, for $\theta,\eta$ in $\Z[\xi]$, then either $\alpha \mid \theta$ or $\alpha \mid \eta$. Since $\Z[\xi]$ is a PID, its prime elements are irreducible elements. Hence, an $\alpha$ is \emph{prime} if it \emph{cannot} be expressed as $ \alpha= \theta \, \eta$ where $ \theta$ and $ \eta $ are not units in $ \Z[\xi]$. Otherwise, $ \alpha $ is \emph{composite}. Primes in $\Z[\xi]$ are divided into three categories which are stated in the theorem below.

\begin{theorem} [Classification of Primes]\label{clasprimeiqed}
Any prime $\gamma$ in $\mathbb{Z}[\xi]$ is associated with a prime that belongs to exactly one of three types of primes, based on $\xi$.
\begin{enumerate}[leftmargin=3.5em]
\item[Type 1:] The prime $\beta$ listed in Table~\ref{table:primetypes}.

\item[Type 2:] The prime $\psi=a+b \, \xi $ such that $q:=N_{\xi}(\psi)=\psi \, \bar{\psi}$ is listed in Table~\ref{table:primetypes}. 

\item[Type 3:] The prime integer $p$ as in Table~\ref{table:primetypes}.
\end{enumerate}
\end{theorem}
\begin{table}[h]
\caption{Classification of primes based on their types of
association as presented in Theorem~\ref{clasprimeiqed}.}
\label{table:primetypes}
\renewcommand{\arraystretch}{1.2}
\centering
\begin{tabular}{c c l l}
\toprule
$\xi$ & Type 1: $\beta$ is & Type 2: $q=\psi \, \bar{\psi}$ is
& Type 3: $p$ is\\
\midrule
$\xi_1$ & $1-\xi_1$ & $\equiv1 \Mod{4}$ & $\equiv3 \Mod{4}$ \\
$\xi_2$ & $\xi_2$ & $\equiv1,3 \Mod{8}$ & $\equiv5,7 \Mod{8}$ \\
$\xi_3$ & $1-\xi_3$ & $\equiv1 \Mod{3}$ & $\equiv2 \Mod{3}$ \\
$\xi_7$ & $1+2\,\xi_7$ & $\equiv1,2,4 \Mod{7}$
& $\equiv3,5,6 \Mod{7}$ \\
\addlinespace
\shortstack[l]{$\xi_{11}$\\{}}
& \shortstack[l]{$1+2\,\xi_{11}$\\{}}
& \shortstack[l]{$\equiv1,3,4,5,9$\\ \qquad $\Mod{11}$}
& \shortstack[l]{$\equiv2,6,7,8,10$\\ \qquad $\Mod{11}$}\\
\bottomrule
\end{tabular}
\end{table}

We use $\gamma$ to denote a generic prime and note that primes $\beta$ and $\psi$ are, up to associates, primitive quadratic integers. Since $\Z[\xi]$ is a UFD, we can write $\eta\in\Z[\xi]\setminus\{0\}$ as
\begin{equation*}
\eta=u \, \beta^{r} \, \psi_{1}^{r_{1}} \, \cdots \, \psi_{m}^{r_{m}} \, \overbar{\psi_{1}}^{r'_{1}} \, \cdots \, \overbar{\psi}_{n}^{r'_{n}} \, p_{1}^{t_{1}} \, \cdots \, p_{k}^{t_{k}}.
\end{equation*}
where $u$ is a unit element, $r \in\{0,1\}$, $r_{i},\,r'_{i},\,t_{i}$ are nonnegative integers, and $m$, $n$, and $k$ are positive integers.

\begin{lemma}\label{elemidealED}
Let $k\in\Z$. Let $\alpha=a+b \, \xi$ and $\theta=c+d \, \xi$ be elements of $\Z[\xi]$. Then $\theta\in \langle k\alpha\rangle$ if and only if $kN_{\xi}(\alpha) \mid R(\theta\bar{\alpha})$ and $kN_{\xi}(\alpha) \mid I(\theta\bar{\alpha})$, where
\[
\renewcommand{\arraystretch}{1.1}
\begin{tabular}{ c | c  }
\toprule
$\xi$ & $R(\theta\bar{\alpha})$ \\ 
\midrule
$\xi_1$ & $ac+bd$ \\ 
$\xi_2$ & $ac+2bd$ \\ 
$\xi_3$ & $c(a-b)+bd$ \\ 
$\xi_7$ & $c(a-b)+2bd$ \\ 
$\xi_{11}$ & $c(a-b)+3bd$\\
\bottomrule
\end{tabular}
\]
and $I(\theta\bar{\alpha})=ad-bc$ for each $\xi$.
\end{lemma}

\begin{IEEEproof}
We observe that
\begin{align*}
\theta\in \langle k\alpha\rangle& \iff \frac{\theta}{k\alpha} \in \Z[\xi]\\
&\iff \frac{R(\theta\bar{\alpha})}{kN_{\xi}(\alpha)}+ \frac{I(\theta\bar{\alpha})}{kN_{\xi}(\alpha)}\xi\in \Z[\xi]\\
&\iff kN_{\xi}(\alpha) \mid R(\theta\bar{\alpha})\mbox{ and } kN_{\xi}(\alpha) \mid I(\theta\bar{\alpha})
\end{align*}
given the respective listed values of $R(\theta\bar{\alpha})$ and $I(\theta\bar{\alpha})$ for $\xi\in\{\xi_{1},\,\xi_{2},\,\xi_{3},\,\xi_{7},\,\xi_{11}\}$.
\end{IEEEproof}

\begin{theorem}\label{jhjpsikuiqed}
A quadratic integer $\eta$ is primitive if and only if $\eta\sim\beta^{r}\psi_{1}^{r_{1}}\cdots \psi_{m}^{r_{m}}$, with $r\in\{0,1\},\;r_{i}$ and $m$ are nonnegative integers, $N_{\xi}(\psi_i)=q_i $ are split primes for each $i$, and $q_i\neq q_j$.
\end{theorem}
\begin{IEEEproof}
A proof is supplied in Appendix A.
\end{IEEEproof}

\begin{corollary}\label{transfrizntozxi}
The norm of a primitive quadratic integer in $\Z[\xi]$ is not divisible by the square of a ramified prime $\ell$ and any inert primes $p$ in $\Z[\xi]$.
\end{corollary}

\begin{lemma}\label{primitiverelprime}
If $\eta=a+b\xi$ is a primitive quadratic integer, then $b$ and $N_{\xi}(\eta)$ are relatively prime. In particular, $a$ and $N_{\xi}(\eta)$ are also relatively prime for $\xi\in \{\xi_{1},\xi_{3}\}$.
\end{lemma}

\begin{IEEEproof}
Given a primitive quadratic integer $\eta=a+b\xi$ with $\gcd(a,b)=1$, let $\gcd(b,N_{\xi}(\eta))=t>1$. Hence, $t$ divides both $b$ and $N_{\xi}(\eta)$, which means that $b=t \, u$ and $N_{\xi}(\eta)=t \, v$ for some $u,v\in\Z$. By the definition of norm in \eqref{norm}, we know that $t\mid a^2$. 

If $a=0$, then $b=\pm 1$ since $\gcd(a,b)=1$. This forces $t=1$, contradicting the assumed $t>1$. If $a=\pm 1$, then $t \mid 1$, a contradiction. If $|a|>1$, then $a = u \, p_{1}^{r_{1}} \, p_{2}^{r_{2}} \cdots p_{k}^{r_{k}}$, with $u\in\{-1,1\}$, $p_{i}$s are distinct primes, and $r_{i}$s are nonnegative integers. Hence, $a^2=p_{1}^{2r_{1}} \, p_{2}^{2r_{2}} \cdots p_{k}^{2r_{k}}$. Since $t\mid a^2$, we obtain $t= p_{1}^{w_{1}} \, p_{2}^{w_{2}} \cdots p_{k}^{w_{k}}$, with $0 \leq w_{i} \leq 2r_{i}$. Hence, there exists a prime $p_{i}$ that divides both $a$ and $t$. Since $t\mid b$, it is clear that $p_{i} \mid b$, contradicting $\gcd(a,b)=1$. Thus, $\gcd(b,N_{\xi}(\eta)) = 1$.

By definition, $N_{\xi_{1}}(\eta)=a^2+b^2$ and $N_{\xi_{3}}(\eta)=a^2+b^2-ab$. Repeating the above reasoning leads us to $\gcd(a,N_{\xi}(\eta))=1$.
\end{IEEEproof}

\begin{example}
Given a quadratic integer $\eta=2+7\xi\in \Z[\xi]$,
\[
\renewcommand{\arraystretch}{1.1}
\begin{tabular}{c|ccccc}
\toprule
$\xi$ & $\xi_1$ & $\xi_2$ & $\xi_3$ & $\xi_7$ & $\xi_{11}$ \\ 
\midrule
$N_{\xi}(\eta)$ & $53$ & $102$ & $39$ & $88$ & $137$ \\
\bottomrule
\end{tabular}.
\]
We have $\gcd(7,N_{\xi}(\eta))= \gcd(2,N_{\xi}(\eta))=1$ for $\xi\in\{\xi_{1},\xi_{3}\}$, whereas $\gcd(2,N_{\xi}(\eta))\neq 1$ for $\xi\in\{\xi_{2},\xi_{7}\}$.
\end{example}

\subsection{On the Quotient Rings of IQED}
Since $\Z[\xi]$ is a principal ideal domain, any ideal is of the form $\langle \eta\rangle$ for some $\eta\in \Z[\xi]$. We define a \emph{congruence relation} in $\Z[\xi]$ modulo $\langle\eta\rangle$ as follows. For any $\alpha,\theta\in \Z[\xi]$, $\alpha\equiv \theta\Mod{\eta}$ if and only if $\alpha-\theta\in \langle\eta\rangle$. For any $\alpha\in \Z[\xi]$, the equivalence class $[\alpha]_{\eta}$ with respect to $\langle \eta\rangle$ is
\begin{equation}
[\alpha]_{\eta}=\{\theta\in \Z[\xi]\,:\, \theta\equiv \alpha\Mod{ \eta}\}.
\end{equation} 
The set $\{[\alpha]_{\eta}\,:\, \alpha\in \Z[\xi]\}$ constitutes a quotient ring, denoted by $\Z[\xi]/\langle \eta\rangle$, of $\Z[\xi]$ with respect to $\langle \eta\rangle$. 

We now provide criteria for equivalence classes in the quotient ring $\Z[\xi]/\langle \eta\rangle$. 

\begin{theorem}\label{classequivringfaciqed}
Let $\eta=a+ b \, \xi=t(m+n\,\xi)\in\Z[\xi]$ and let $t=\gcd(a,b)$ be such that $\gcd(m,n)=1$. For any given $x+y \, \xi$ and $x'+y' \, \xi \in \Z[\xi]$, the class $ [x+y \, \xi]_{\eta}=[x'+y'\xi]_{\eta} $ if and only if 
\begin{align*}
y' &\equiv y\Mod{t} \mbox{ and } \\ 
n(x'-x) &\equiv m(y'-y)\Mod{(t \, N_{\xi}(m+n \, \xi))},
\end{align*}
or 
\begin{align*}
& (m+n)(x'-x)  \equiv \\
& \quad \begin{cases}
(n-m)(y-y') \Mod{(tN_{\xi_{1}}(m+n \, \xi_{1}))},\\ 
(2n-m)(y-y') \Mod{(tN_{\xi_{2}}(m+n \, \xi_{2}))} \mbox{ and}\\ 
\end{cases}\\
& m(x'-x) \equiv \\
& \quad \begin{cases} (n-m)(y-y') \Mod{(tN_{\xi_{3}}(m+n \, \xi_{3})},\\ 
(2n-m)(y-y')\Mod{(tN_{\xi_{7}}(m+n \, \xi_{7}))},\\ 
(3n-m)(y-y')\Mod{(tN_{\xi_{11}}(m+n \, \xi_{11}))}.
\end{cases}
\end{align*}
In particular, if $0\leq x'<t \, N_{\xi}(m+n \, \xi)$ and $0\leq y'<t$, then the class $ [x+y \, \xi]_{\eta}=[x'+y'\xi]_{\eta} $ if and only if 
\begin{align}\label{invcd}
y' & =y \Mod{t} \mbox{ and }\notag\\ 
x' & = x-mn^{-1} (y-y') \Mod{(t \, N_{\xi}(m+n\,\xi))}, 
\end{align}
whenever $\gcd(n,t)=1$, or
\begin{equation}\label{invcd5}
x'=
\begin{cases}
x+(m+n)^{-1}(n-m)(y-y') \\
\qquad \Mod{(t \, N_{\xi_{1}}(m+n \, \xi_{1}))}\\
\qquad \mbox{ if } \gcd(m+n,t \, N_{\xi_{1}}(m+n \, \xi_{1}))=1,\\
x+(m+n)^{-1}(2n-m)(y-y') \\
\qquad \Mod{(t \, N_{\xi_{2}}(m+n \, \xi_{2}))}\\
\qquad \mbox{ if } \gcd(m+n,t \, N_{\xi_{2}}(m+n \, \xi_{2}))=1,\\
x+(m^{-1}n-1)(y-y') \Mod{t \, N_{\xi_{3}}(m+n \, \xi_{3})}\\
\qquad \mbox{ if } \gcd(m,t \, N_{\xi_{3}}(m+n \, \xi_{3}))=1,\\
x+(2m^{-1}n-1)(y-y')\Mod{tN_{\xi_{7}}(m+n \, \xi_{7})}\\
\qquad \mbox{ if } \gcd(m,tN_{\xi_{3}}(m+n \, \xi_{3}))=1,\\
    x+(3m^{-1}n-1)(y-y')\Mod{tN_{\xi_{11}}(m+n \, \xi_{11})}\\ 
    \qquad \mbox{ if } \gcd(m,tN_{\xi_{3}}(m+n \, \xi_{3}))=1.
\end{cases}   
\end{equation}
\end{theorem}

\begin{IEEEproof}
A proof is given in Appendix B.
\end{IEEEproof}

Let $\eta\in \Z[\xi]\setminus\{0\}$. Then $\eta=a+b \, \xi=r(m+n \, \xi)$, with $r=\gcd(a,b)$ so that $\gcd(m,n)=1$. The complete set of residue classes in $\Z[\xi_{1}]/\langle \eta\rangle$ and $\Z[\xi_{3}]/\langle \eta\rangle$ are available in \cite{Dresden2005} and \cite{Ozkan2013}, respectively. We can state and prove a complete set of residue classes in the five IQEDs.

\begin{theorem}\label{quotientringiqed}
Given nonzero $\eta=a+b \, \xi=t(m+n \, \xi)\in\Z[\xi]$ such that $\gcd(a,b)=r$ and $\gcd(m,n)=1$, the complete set of residue classes is
\begin{multline}\label{eq:residue}
\Z[\xi]/\langle\eta\rangle= \\
\{[x+y \, \xi]_{\eta}\,:\, 0\le x<t \, N_{\xi}(m+n \, \xi),\; 0\le y<t\},\\
\mbox{where }
[x+y \, \xi]_{\eta}=x+y \, \xi+\langle\eta\rangle.
\end{multline}
\end{theorem}

\begin{IEEEproof}
We first establish that the given equivalence classes in Theorem \ref{classequivringfaciqed} are mutually distinct. Let $[x_{1}+y_{1}\xi]_{\eta}=[x_{2}+y_{2}\xi]_{\eta}$ with $0\leq x_{1},x_{2}<t \, N_{\xi}(m+n\xi)$ and $0\leq y_{1},y_{2}<t$, hold $x_{1}=x_{2}$ and $y_{1}=y_{2}$. We show that an element $x+y\xi$ belong to one of the equivalence classes. 

Since $\gcd(m.n)=1$, there exist $u,v\in\Z$ such that $mu+nv=1$. Then we have $m \, t \, u+n \, t \, v=t$. Note that
\begin{multline*}
t\xi-(mt+nt\xi)u\xi-(mt+nt\xi)v-(mt+nt\xi)u \\
= ntu-mtv-mtu \in \R.
\end{multline*}
This mean that $t\xi\equiv ntu-mtv-mtu \Mod{mt+nt\xi}$ so that $[x+y\xi]_{\eta}=[x'+y'\xi]$ for some $0\leq y'<t$ and it clear that $t \, N_{\xi}(m+n\xi)\in\langle m+n\xi\rangle$ imply that $[x+y\xi]_{\eta}=[x"+y"\xi]_{\eta} $ for some $0\leq x"<t \, N_{\xi}(m+n\xi)$. 
\end{IEEEproof}

Theorem \ref{classequivringfaciqed} is useful to find a representative of a class of any quadratic integer $\alpha$ in $\Z[\xi]/\langle\eta\rangle$ when $ \eta=a+b\xi=t(m+n\xi) $ and either $m$ or $n$ is relatively prime to $t=\gcd(a,b)$. It is then natural to define the homomorphism 

\begin{align}\label{pietas}
&\pi_{\eta}:\Z[\xi]\rightarrow \Z[\xi]/\langle \eta\rangle \mbox{ sending }\notag \\
&x+y\xi \mapsto \pi_{\eta}(x+y\xi)=[x'+y'\xi]_{\eta} = x'+y'\xi+\langle\eta\rangle
\end{align}
whenever \eqref{invcd} and \eqref{invcd5} are satisfied. Algorithm \ref{algcrs} calculates $\pi_{\eta}(\alpha)$ for any $\alpha\in\Z[\xi]$. The function $\pi_{\eta}$ is a modulo function on $\Z[\xi]$.

\begin{algorithm}
\caption{A representative class of $\Z[\xi]/\langle\eta\rangle$}
\label{algcrs}
\textbf{Input:} Eisenstein integers 
\[
\alpha=x+y\xi \mbox{ and } 
\eta=a+b\xi=t(m+n\xi) \neq 0,
\]
with $t=\gcd(a,b)$ so that $\gcd(m,n)=1$. \\
\textbf{Output:} $x'+y'\xi$ with $0\leq x'<t \, N_{\xi}(m+n\xi),\,0\leq y'<t$.
\begin{enumerate}
\item $y' \gets y \Mod{t}$
\item \textbf{if} $\gcd(n,t)=1$, \textbf{then} \[x' \gets x - m \, n^{-1} (y - y') \Mod{t \, N_{\xi}(m+n\xi)}\]
\item \textbf{if} $\gcd(m+n,tN_{\xi_{1}}(m+n\,\xi_{1}))=1$, \textbf{then} 
\[
x' \gets x + (m+n)^{-1}(n-m) (y - y') \Mod{tN_{\xi_{1}}(m+n\,\xi_{1})}
\]
\textbf{elif} $\gcd(m+n,tN_{\xi_{2}}(m+n\,\xi_{2}))=1$, \textbf{then} 
\[
x' \gets x + (m+n)^{-1}(2n-m)(y - y') \Mod{tN_{\xi_{2}}(m+n\xi_{2})}
\]
\textbf{elif} $\gcd(m,tN_{\xi_{3}}(m+n\,\xi_{3}))=1$, \textbf{then} 
\[
x' \gets x + (m^{-1} \, n - 1)  (y - y') \Mod{tN_{\xi_{3}}(m+n\xi_{3})}
\]
\textbf{elif} $\gcd(m,tN_{\xi_{7}}(m+n\,\xi_{7}))=1$, \textbf{then} 
\[
x' \gets x + (2m^{-1} \, n - 1)  (y - y') \Mod{tN_{\xi_{7}}(m+n\xi_{7})}
\]
\textbf{else} $\gcd(m,tN_{\xi_{11}}(m+n\,\xi_{11}))=1$, \textbf{then} 
\[
x' \gets x + (3m^{-1} \, n - 1)  (y - y') \Mod{tN_{\xi_{11}}(m+n\xi_{11})}
\]
\item \textbf{return} $x' + y'\xi$
\end{enumerate} 
\end{algorithm}

\subsection{Division Algorithm}
We recall the division algorithm in $\Z[\xi]$. For every $\alpha, \eta \in \mathbb{Z}[\xi]$, with 
$\eta\neq 0$, there exists a quotient $ \theta$ and a remainder $\delta$ in $\mathbb{Z}[\xi]$ such that $\alpha=\theta\eta+\delta$ with $\delta=0$ or $N_{\xi}(\delta )<N_{\xi}(\eta )$. Hence, 
$\delta=\alpha-\theta\eta$. To find the remainder $\delta$ with the smallest norm, $\theta\eta$ must be as close as possible to $\alpha$. Equivalently, the quotient $\theta$ must be as close as possible to $\alpha/\eta$. Therefore, 
\begin{equation*}
	\delta=\alpha\Mod{\eta}=\alpha-Q_{\langle \eta\rangle}(\alpha)=\alpha-Q_{\Z[\xi]}(\alpha/\eta)\cdot\eta,
\end{equation*}
with $Q_{\langle \eta\rangle}(\alpha) :=\argmin_{\lambda\in\langle \eta\rangle}\|\alpha-\lambda\|^2 $ measuring the squared Euclidean distance from $\alpha\in\Z[\xi]$ to the nearest point in the lattice $\langle\eta\rangle$. 

Let 
\begin{equation}\label{eq:SEdistance}
Q_{\Z[\xi]}\left(\frac{\alpha}{\eta}\right) := \argmin_{\lambda\in \Z[\xi]} 
\left\|\frac{\alpha}{\eta}-\lambda\right\|^2 
\end{equation}
denote the squared Euclidean distance from $\displaystyle{\frac{\alpha}{\eta}}\in\C$ to the nearest point in the lattice $\Z[\xi]$. We have 
\begin{equation*}
Q_{\Z[\xi]}\left(\frac{\alpha}{\eta}\right)=
\begin{cases}
\lfloor \alpha/\eta\rceil= \lfloor x+y\sqrt{d}\rceil 
=\lfloor x \rceil+\lfloor y \rceil\sqrt{d}, \\
\quad \mbox{if } d\in\{-1,-2\}, \\[0.5em]
\min \left\{Q_{\Z[\sqrt{d}]}\left(\frac{\alpha}{\eta}\right),Q_{\xi_{-d}+\Z[\sqrt{d}]}\left(\frac{\alpha}{\eta}\right)\right\},\\
\quad \mbox{if } d\in\{-3,-7,-11\}.
\end{cases}
\end{equation*}
Hence, $\mu_{\eta}={\rm mod}_{\langle \eta\rangle}(\alpha)$ is the quantization error in the Voronoi region of $\langle \eta\rangle$, which is given by 
\begin{equation}\label{eq:Voronoi}
\mathcal{V}_{\langle \eta\rangle}(0):=\{x\in\C\;:\;\|x\|\leq \|x-\lambda\|,\;\forall \lambda\in \langle \eta\rangle\}.
\end{equation}
The remainder is called reduced element modulo nonzero $\eta$. We reproduce a method to compute a remainder when dividing $\alpha$ by $\eta$, provided in \cite{Vazquez2014a} and \cite{Vazquez2014}, as Algorithms \ref{algo1remxi12} and \ref{algo1remxi3711}.

\begin{algorithm}
\caption{Algorithm to compute a remainder when dividing $ \alpha$ by $\eta \neq 0$ (closest vector algorithm in $\Z[\xi]$ for $\xi\in\{\xi_{1}, \xi_{2}\}$)} 
\label{algo1remxi12}
\textbf{Input:} $\alpha$, $\eta \neq 0$, and $d\in \{-1,-2\}$.\\
\textbf{Output:} A remainder $\delta$ when $\alpha$ is divided by $\eta$.
\begin{enumerate}
\item Calculate the complex number 
\[
z=\frac{\alpha}{\eta}=
\frac{\alpha\bar{\eta}}{N_{\xi}(\eta)}= 
a+b\sqrt{d}.
\]
\item Calculate the nearest quadratic integer $\theta\in\Z[\xi]$ as 
      \begin{equation*}
         Q_{\Z[\xi]}(z) =\theta=\lfloor a\rceil+\lfloor b\rceil\sqrt{d}   
      \end{equation*}
      where $\lfloor \cdot\rceil$ denotes rounding to the nearest integer.
\item $\delta  \gets \alpha-\eta\theta$. \label{linec}
\end{enumerate} 
\end{algorithm}

\begin{algorithm}
\caption{A remainder when $\alpha$ is divided by $\eta$, which specifies a closest vector to the ideal lattice $\langle\eta\rangle$ (closest vector algorithm in $\Z[\xi]$ for $\xi\in\{\xi_{3},\xi_{7},\xi_{11}\}$)}
\label{algo1remxi3711}

\textbf{Input:} $\alpha$, $\eta \neq 0$, and $\delta \in \{-3,-7,-11\}$.\\
\textbf{Output:} A remainder $\delta$ when $\alpha$ is divided by $\eta$.
\begin{enumerate}
\item $z\gets \displaystyle{\frac{\alpha}{\eta}} = \re(z)+\im(z)i$.
\item The nearest quadratic integers $\theta_{1}$ and $\theta_{2}$ in $\Z[\xi]$ are 
\[
Q_{\Z[\sqrt{d}]}(\alpha/\eta) = \theta_{1} \gets\lfloor \re(z)\rceil + \left\lfloor \frac{\im(z)}{\sqrt{-d}}\right\rceil \, \sqrt{d}
\]
and 
\begin{multline*}
Q_{\xi_{-d}+\Z[\sqrt{d}]}(\alpha/\eta)=\theta_{2} \gets \\
\lfloor \re(z-\xi_{-d})\rceil +\left\lfloor \frac{\im(z-\xi_{-d})}{\sqrt{-d}} \right\rceil \, \sqrt{d}+\xi_{-d},
\end{multline*}
where $\lfloor\cdot\rceil$ denotes the rounding to the nearest integer. 
\item  $\delta_{1}\gets\alpha-\eta \, \theta_{1}$ and $\delta_{2}\gets\alpha-\eta \, \theta_{2}$.
\item 
\begin{equation}\label{mueta2}
\delta \gets \alpha \Mod{\eta} = 
\begin{cases}
\delta_{1}\mbox{, if } 
\|\delta_{1}\| < \|\delta_{2}\| \mbox{ or } 
\|\delta_{1}\|=\|\delta_{2}\|\\ 
\quad \mbox{and } \re(\theta_{1})<\re(\theta_{2}),\\
\delta_{2}\mbox{, if } 
\|\delta_{2}\| < \|\delta_{1}\| \mbox{ or } 
\|\delta_{1}\|=\|\delta_{2}\|\\ 
\quad \mbox{and } \re(\theta_{2})<\re(\theta_{1}).
\end{cases}  
\end{equation}
\end{enumerate} 
\end{algorithm}

We have the following results from Algorithms \ref{algo1remxi12} and \ref{algo1remxi3711}.
\begin{enumerate}
    \item $\alpha=\theta\eta+\delta$ and $N_{\xi}(\delta)<N_{\xi}(\eta)$.
    \item $\theta \, \eta$ is an element in $\langle \eta\rangle=\{\lambda\eta\,:\,\lambda\in\Z[\xi]\}$ that is closest to $\alpha$.
    \item $\delta$ is a smallest representative of its congruence class modulo $\eta$.
    \item The division algorithm guarantees a unique output $\delta$ for any input in $\alpha+\langle \eta\rangle$.
\end{enumerate}

Since the remainder $\delta$ is a representative class with smallest norm of the congruence class modulo $\eta$, 
\[
N_{\xi}(\delta)\leq N_{\xi}(\alpha).
\]
Fixing a nonzero $\eta\in \Z[\xi]$, we define the modulo mapping 
\begin{equation}\label{modfunct}
\mu_{\eta} : \Z[\xi] \to \Z[\xi]/\langle \eta\rangle \mbox{, sending }
\alpha \mapsto \delta+\langle \eta\rangle
\end{equation}
for any $\alpha\in\Z[\xi]$, with $\delta=\alpha \Mod{\eta}$ found by Algorithms \ref{algo1remxi12} and \ref{algo1remxi3711} . The mapping $\mu_{\eta}$ in \eqref{modfunct} is a modulo lattice operation with the output guaranteed to be in the region $\mathcal{V}_{\langle \eta\rangle}(0)$ given in \eqref{eq:Voronoi}.

\section{Quotient Rings as Code Alphabet Sets}\label{sec:three}

This section discusses quotient rings of an IQED as alphabet sets and constructs signal constellations over them. 

By Theorem\ref{quotientringiqed}, the complete residue system modulo $\eta$,
\begin{equation}\label{alphabet1iqed}
\mathcal{R}_{\eta}=\{x+y \, \xi\,:\, 0\le x<t \, N_{\xi}(m+n \, \xi),\; 0\le y<t\}\}\subset\Z[\xi]
\end{equation} is a ring under the modulo function $\pi_{\eta}$ from \eqref{pietas}.

By using $\mu_n$ in \eqref{modfunct},
\begin{equation}\label{codealphabiqed}
\mathcal{A}_{\eta}=
\left\{\mu_{\eta}(x+y\xi)\,:\, x+y\xi\in\mathcal{R}_{\eta}\right\} \subset \Z[\xi]
\end{equation}
represents the quotient ring $\Z[\xi]/\langle \eta\rangle$. Thus, $\mathcal{A}_{\eta}$ is also a complete residue system modulo $\eta$ and can be considered as a ring under modulo function $\mu_{\eta}$. 
By \eqref{codealphabiqed}, the following assertions hold.

\begin{description}
	\item[Case 1.] If $\eta=a+b\,\xi$ is a primitive element, then
	\begin{equation*}
		\mathcal{A}_{\eta}=\{x\Mod{\eta}\,:\, 0\leq x<N_{\xi}(\eta) \}.
	\end{equation*}
	\item[Case 2.] If $\eta=a+b\,\xi$ is non primitive, that is whenever $\gcd(a,b)=t>1$, then
	\begin{multline*}
		\mathcal{A}_{\eta} = \left\{x+y\,\xi\Mod{\eta} \, :\right.\\
		\left. 0\leq x<t \, N_{\xi}(m+n\,\xi),\;0\leq y<t \right\}.
	\end{multline*}
\end{description}

The quotient ring $\mathbb{Z}[\xi]/\langle \eta\rangle$ can be regarded as a nested lattice  with $\mathbb{Z}[\xi]$ as the \emph{fine lattice} and $\langle\eta\rangle$ as the \emph{shaping lattice}. Therefore, $ \mathcal{A}_{\eta}$ is a Voronoi constellations with $N_{\xi}(\eta)$ elements. Thus, $\mathcal{A}_{\eta}=\Z[\xi]\cap \mathcal{V}_{\langle \eta\rangle}(0)$. By seeing $\mathcal{A}_{\eta}$ as a representation of the quotient ring $\Z[\xi]/\langle\eta\rangle$, we can use both addition and multiplication. Looking at $\mathcal{A}_{\eta}$ as a nested lattice, \textit{i.e.}, as a group code, we only consider addition in $\mathcal{A}_{\eta}$ and scalar multiplication in $\mathcal{A}_{\eta}$ with the scalars taken from $\Z$. The first point of view is more general, since $\Z\subset \Z[\xi]$.

Since both $\mathcal{R}_{\eta}$ and $\mathcal{A}_{\eta}$ are representative classes of quotient ring $\Z[\xi]/\langle \eta\rangle$ and $\alpha\equiv \mu_{\eta}(\alpha)\in \mathcal{A}_{\eta}$ for every $\alpha\in \mathcal{R}_{\eta}$, there is a one-to-one correspondence between $\alpha\in \mathcal{R}_{\eta}$ and $\mu_{\eta}(\alpha)\in \mathcal{A}_{\eta}$. Hence, for a given $\delta\in \mathcal{A}_{\eta}$, we can find $\alpha\in \mathcal{R}_{\eta}$ such that $\mu_{\eta}(\alpha)=\delta$ by the mapping $\pi_{\eta}$ in \eqref{pietas}. 

We note that $\mu_{\eta}$ and $\pi_{\eta}$ extend naturally to vectors by mapping the elements of the vector componentwise to those of another vector.

Let a primitive quadratic integer $\alpha$ in $\Z[\xi_{j}]$ and a primitive quadratic integer $\eta$ in  $\Z[\xi_{k}]$ such that $N_{\xi_{j}}(\alpha)=n=N_{\xi_{k}}(\eta)$ and $j\neq k$ be given. Hence, $\Z[\xi_{j}]/\langle \alpha\rangle\cong\Z_{n}\cong\Z[\xi_{k}]/\langle \alpha\rangle$ by \eqref{isomprimitive} in Theorem \ref{isomenkripeiqed}. By using modulo functions $\mu_{\alpha}$, $\mu_{\eta}$, $\pi_{\alpha}$, and $\pi_{\eta}$, we can switch from signal constellations in $\mathcal{A}_{\alpha}\subset\Z[\xi_{j}]$ to $\mathcal{A}_{\eta}\subset\Z[\xi_{k}]$ and vice versa via elements in $\Z_{n}$. Diagram \ref{diagsigiqed} provides an illustration.

\begin{equation}
\begin{gathered}
\begin{tikzcd}[
    column sep=0.8cm,
    ampersand replacement=\&
]
\mathcal{A}_{\alpha}
  \arrow[r, shift left=2.5pt, "\mu_{\alpha}"]
\&
\Z_n
  \arrow[l, shift left=2.5pt, "\pi_{\alpha}"]
  \arrow[r, shift left=2.5pt, "\mu_{\eta}"]
\&
\mathcal{A}_{\eta}
  \arrow[l, shift left=2.5pt, "\pi_{\eta}"]
\end{tikzcd}
\quad\text{mapping}\\[6pt]
x+y\,\xi_j
\longleftrightarrow [a]_n
\longleftrightarrow u+v\,\xi_k.
\end{gathered}
\label{diagsigiqed}
\end{equation}

\begin{example}
Let primitive primes 
\[
\psi_{1}=2+3\xi_{1}\in\Z[\xi_{1}] \mbox{ and }
\psi_{2}=3+4\xi_{3}\in\Z[\xi_{3}]
\]
with $N_{\xi_{1}}(\psi_{1})=13=N_{\xi_{3}}(\psi_{2})$ be given. By Theorem \ref{jhjpsikuiqed}, $\psi_{1}^{2}$ and $\psi_{2}^{2}$ are primitive quadratic integers with norm 169. Therefore, by  \eqref{isomprimitive} in Theorem \ref{isomenkripeiqed}, we have 
\[
\Z[\xi_{1}]/\langle \psi_{1}^2\rangle\cong \Z_{169}\cong\Z[\xi_{3}]/\langle \psi_{2}^2\rangle.
\]
Using modulo functions $\mu_{\psi_{1}^{2}}$, 
$\mu_{\psi_{2}^{2}}$, $\pi_{\psi_{1}^{2}}$, and 
$\pi_{\psi_{2}^{2}}$ in the relevant rings, we can switch from signal constellations in $\mathcal{A}_{\psi_{1}^{2}}\subset\Z[\xi_{1}]$ to those in $\mathcal{A}_{\psi_{2}^{2}}\subset\Z[\xi_{3}]$ and vice versa via elements in $\Z_{169}$. 
\end{example}

For $\eta=n\in\N$, we have $\Z[\xi]/\langle n\rangle\cong \Z_{n}[\xi]$ by \eqref{isomn} in Theorem \ref{isomenkripeiqed} and $\Z_{n}[\xi]\cong \Z_{n}\times \Z_{n}$. Addition and multiplication in $\Z_{n}\times \Z_{n}$ are defined, respectively, as  
\begin{align*}
    (a,b)+(c,d)&=(a+c, b+d) \mbox{ and}\\
    (a,b)\cdot(c,d)&=(A,B),
\end{align*}
with $A$ and $B$ as in \eqref{multoperiqed} and $a,b,c,d\in\Z_{n}$. Hence, there exists a one-to-one correspondence between $[x]_{n}+[y]_{n}\xi$ with signal point $x+y\xi\Mod{n}$ in $\mathcal{A}_{n}$ and element $(a,b)$ in $\Z_{n}\times \Z_{n}$. 

We have $\Z_{n}[\xi_{j}]\cong \Z_{n}[\xi_{k}]$ with $j\neq k$ as $\Z$-module but not as a ring. By using modulo functions $\mu_{n}$ and $\pi_{n}$, we can switch from signal constellations in $\mathcal{A}_{n}\subset\Z[\xi_{j}]$ to those in $\mathcal{A}_{n}\subset\Z[\xi_{k}]$ and vice versa via elements in $\Z_{n}\times\Z_{n}$.

\begin{example}
For $n=8$, we have 
\[
\Z[\xi_{1}]/\langle 8\rangle\cong\Z_{8}[\xi_{1}]\cong\Z_{8}[\xi_{3}]\cong\Z_[\xi_{3}]/\langle 8\rangle
\]
with $64$ elements. The modulo functions $\mu_{8}$ and $\pi_{8}$ enable us to switch from signal constellations in $\mathcal{A}_{8}\subset\Z[\xi_{1}]$ to those in $\mathcal{A}_{8}\subset\Z[\xi_{3}]$ and vice versa via elements in $\Z_{8}\times\Z_{8}$.     
\end{example}

To map bits to constellations, $\eta $ must be chosen as a power of two. Specifically, for $\eta =2^k$, Theorem \ref{isomenkripeiqed} gives the isomorphism
$\mathbb{Z}[\xi ]/\langle 2^k\rangle \cong \mathbb{Z_{\mathnormal{2^k}}}[\xi ]$,
which leads to signal constellations $\mathcal{A_{\mathnormal{2^k}}} $ containing $2^{2k}$ elements.


In terms of the Euclidean distance, we have the following known bound on the covering radius of lattices $\Z[\xi]$ from \cite{Lyu2020}.
\begin{equation*}
    r_{\rm cov}(\Z[\xi])=
    \begin{cases}
        \displaystyle{\frac{\sqrt{1-d}}{2}}&\text{if}\;\xi=\sqrt{d}\mbox{, with } d<0,\\[0.7em]
        \displaystyle{\frac{1-d}{4\sqrt{-d}}}&\text{if}\;\xi=\displaystyle{\frac{-1+\sqrt{d}}{2}} \mbox{, with } d<0.\\
    \end{cases}
\end{equation*}
Let $\eta:=a+b\xi=t(m+n\xi)\in \Z[\xi]\setminus\{0\}$, with $\gcd(a,b)=t$. Since every $\alpha\in \mathcal{A}_{\eta}$ belong to a Voronoi region of $\langle\eta\rangle$, then its Euclidean distance $\|\alpha\|$ is bounded above by 
\begin{equation*}
\begin{cases}
        \displaystyle{\frac{\sqrt{1-d}}{2}} \, \|\eta\|&\text{if}\;d\in\{-1,-2\},\\[0.7em]
        \displaystyle{\frac{1-d}{4\sqrt{-d}}} \, 
        \|\eta\|&\text{if}\;d\in\{-3,-7,-11\}.
    \end{cases}
\end{equation*}
It is therefore clear that, for any $\mathbf{u}\in \mathcal{A}_{\eta}^{k}$, we have 
\begin{equation*}
  \|\mathbf{u}\| \leq 
  \begin{cases}
    \displaystyle{\frac{\sqrt{1-d}}{2}} \, \|\eta\|\,k&\text{if}\;d\in\{-1,-2\},\\[0.7em]
        \displaystyle{\frac{1-d}{4\sqrt{-d}}} \, 
        \|\eta\|\,k&\text{if}\;d\in\{-3,-7,-11\}.
    \end{cases}
\end{equation*}
A nonzero element $\alpha$ in $\mathcal{R}_{\eta}$ has maximum Euclidean distance  $t \, N_{\rho}(m+n\rho)-1$. Hence, $\|\mathbf{u}\| \leq (t \, N_{\xi}(m+n\xi)-1) \, k$ for any $\mathbf{u} \in \mathcal{R}_{\eta}^{k}$.

For the different primes in $\Z[\xi]$, we have the respective isomorphisms involving finite fields.
\begin{equation*}
\Z[\xi]/\langle \gamma\rangle\cong 
\begin{cases}
    \Z_{\ell} \mbox{, if } \gamma\sim \beta 
    \mbox{ with ramified prime } \ell=N_{\xi}(\beta),\\
    \Z_{q} \mbox{, if } \gamma\sim \psi \mbox{ with split prime } q=N_{\xi}(\psi),\\
    \Z_{p}[\xi] \mbox{, if } \gamma \mbox{ is an associate of an inert prime } p.
\end{cases}
\end{equation*}
For any field $R_{\gamma}\in\{\mathcal{R}_{\gamma},\mathcal{A}_{\gamma}\}$ and a fixed prime $ \gamma\in\Z[\xi]$, we can construct a Euclidean domain $R_{\gamma}[X]$ and, subsequently, a field extension $ R_{\gamma}^{(n)} $, which is the quotient ring 
\[ 
R_{\gamma}[X]/\langle g(X)\rangle.
\]
The maximal ideal $ \langle g(X)\rangle $ is generated by an irreducible polynomial $ g(X)$ of degree $n$ in $ R_{\gamma}[X]$. If $\alpha$ denotes the coset $ X+\langle g(X)\rangle$, then $ g(\alpha)=0 $ and the corresponding field extension is
\[
R_{\gamma}^{(n)} = \left\{ \sum_{j=0}^{n-1} a_{j} \, \alpha^{j} \, : \, a_{j} \in R_{\gamma}\right\}.
\]

Generally, the $n$-degree extension field $R_{\gamma}^{(n)}$ of $ R_{\gamma}$ is of size $ N_{\xi}(\gamma)^{n}$ and $\left(R_{\gamma}^{(n)}\right)^{\ast} := R_{\gamma}^{(n)}\setminus\{0\} $ is a multiplicative cyclic group of order $N_{\xi}(\gamma)^{n}-1$.

We note that $\mathcal{A}_{\eta}$ is a \emph{constellation} of $N_{\xi}(\eta)$ elements whose total squared Euclidean distance is minimum. The \emph{average energy} of a constellation is the expected energy when all elements are used with equal
probability.

The Euclidean and squared Euclidean distances of quadratic integers $\alpha \neq \theta$ are defined, respectively, as 
\begin{align*}
	d_{\rm E}(\alpha,\theta) &=\|\alpha-\theta\| \mbox{ and}\\
	d_{\rm E}^{2}(\alpha,\theta) &=\|\alpha-\theta\|^{2}=N_{\xi}(\alpha-\theta).
\end{align*}
Hence, the average energy of $\mathcal{A}_{\eta}$ with respect to the squared Euclidean distance is
\begin{align}
E^{2}(\mathcal{A}_{\eta}) &= \frac{1}{N_{\xi}(\eta)} \sum_{\alpha\in \mathcal{A}_{\eta}}N_{\xi}(\alpha) 
\end{align}

The Euclidean distance of two signal points $\alpha,\theta\in \mathcal{A}_{\eta}$ are  
\begin{align*}
d_{\rm E}(\alpha,\theta)&=\|\alpha-\theta\|=\sqrt{N_{\xi}(\alpha-\theta)}.
\end{align*}
The minimum Euclidean distance of the constellation is, therefore,
\begin{align*}
d_{\rm E}(\mathcal{A}_{\eta}) &=
\min_{\substack{\alpha,\theta\in \mathcal{A}_{\eta}\\ \alpha\neq\theta}}d_{\rm E}(\alpha,\theta).
\end{align*}

In terms of decreasing density, Eisenstein integers $\Z[\xi_{3}]$ form the densest two dimensional lattice, followed by $\Z[\xi_{1}]$, 
$\Z[\xi_{7}]$, $\Z[\xi_{2}]$, and $\Z[\xi_{11}]$. The average energy of signal constellations $\mathcal{A}_{\eta}$ in denser lattice has smaller average energy than in the other lattices. 

\section{Set Partitioning on Quotient Rings of IQED}\label{sec:four}
This section introduces set partitioning technique over IQEDs. We exclude Eisenstein integers from the treatment as this has been done in \cite{Hadi2025a}.

The minimum squared Euclidean distance in the constellations $\mathcal{A}_{\eta}$ is $d^{2}_{\rm E}(\mathcal{A}_{\eta})=1$. The proposed construction allows for a natural partitioning into additive subgroups and their cosets. Doing this may increase the minimum distances and simplify their exact determination. We begin our treatment with a corollary from a known result. As an extension of Proposition 1 in \cite{Stern2019} for Eisenstein integers to other IQEDs, we have the following theorem.

\begin{theorem}\label{addsubgrupiqed}
Let $A$ be an additive subgroup of $\Z[\xi]/\langle \eta\rangle$ with respect to addition modulo $\mu_{\eta}(\cdot )$. If $A'=c+A$ with $c\notin A$ is a coset of $A$, then 
\begin{equation*}
    d^{2}_{\rm E}(A)=d^{2}_{\rm E}(A')=\min_{\alpha\in A\setminus\{0\}}N_{\xi}(\alpha).
\end{equation*}
\end{theorem}

\begin{IEEEproof}
We note that $A$ is well-defined because addition with respect to the modulo function $\mu_{\eta}$ in the quotient ring $\Z[\xi]/\langle \eta\rangle$ has $\mathcal{A}_{\eta}$ as a representative class. 

Consider distinct elements $\alpha,\theta\in A$ with squared Euclidean distance $d_{\rm E}(\alpha,\theta)=N_{\xi}(\alpha-\theta)$. Letting $z=\mu_{\eta}(\alpha-\theta)$, we use Algorithms \ref{algo1remxi12} and \ref{algo1remxi3711} to ensure that $N_{\xi}(\alpha-\theta)\geq N_{\xi}(z)$ and derive 
\[
d^{2}_{\rm E}(A)=\min_{\substack{\alpha,\theta\in A\\\alpha\neq \theta}} d_{\rm E}(\alpha,\theta)\geq \min_{z\in A\setminus\{0\}}N_{\xi}(z).
\]
Since $d_{\rm E}(z,0)=N_{\xi}(z)$, equality holds.

We shift our attention to distance within the cosets. If $x,y\in A'$, then $x=a+c$ and $y=b+c$ for some $a,b\in A$. All cosets have the same minimum squared Euclidean distance as $d_{\rm E}(x,y)=N_{\xi}(x-y)=N_{\xi}(a-b)$.
\end{IEEEproof}

To obtain a larger minimum distance than that of the original set, we partition $R_{\eta}$ in \eqref{alphabet1iqed} into equal-sized subsets by determining a subgroup $H$ of $\Z[\xi]/\langle\eta\rangle$ and its cosets
\[
H=H^{(0)}, H^{(1)},\ldots, H^{\left(\frac{N_{\xi}(\eta)}{|H|}-1\right)}.
\]
They correspond to $\mathcal{A}_{\eta}^{(0)}, \mathcal{A}_{\eta}^{(1)},\ldots,\mathcal{A}_{\eta}^{\left(\frac{N_{\xi}(\eta)}{|H|}-1\right)}$, each with $|H|$ elements. We avoid any subgroup that contains some units in $\Z[\xi]$ since its minimum distance must be $1$.

\begin{example}
If $\eta\sim n\in \N$, that is, $\gcd(a,b)=n$, then 
$\Z[\xi]/\langle\eta\rangle \cong \Z[\xi]/\langle n\rangle \cong \Z_{n}[\xi]$ of order $n^2$. We observe that 
 \begin{align*}
    H_{1}&:=\{a+0\xi\,:\, a\in\Z_{n}\}\subset\Z_{n}[\xi] \mbox{ and}\\
     H_{2}&:=\{0+b\xi\,:\, b\in\Z_{n}\}\subset\Z_{n}[\xi]
\end{align*}
are subgroups of $\Z_{n}[\xi]$ of order $n$. The respective cosets of $H_{1}$ and $H_{2}$ are 
\begin{align*}
H_{1}^{(k)} &=k\xi+H_{1}= \{k\xi+z\,:\, z\in H_{1}\} \\
&=\{a+k\xi\,:\, a\in \Z_{n}\} \mbox{ and}\\
H_{2}^{(k)} &=k+H_{2}= \{k+z\,:\, z\in H_{2}\} =\{k+b\xi\,:\, b\in \Z_{n}\},
\end{align*}
for each $k \in \{0,1,\ldots,n-1\}$.
The subsets correspond to the respective sets $\mathcal{A}_{n}^{(0)}, \mathcal{A}_{n}^{(1)},\ldots,\mathcal{A}_{n}^{(n-1)}$, each with $n$ elements, but the minimum distance remains $1$. 
\end{example}

\begin{example}
For $\eta=a+b\xi=t(c+d \, \xi)$ with $\gcd(a,b)=t$, $1<t<n$, and $\gcd(c,d)=1$, Theorem \ref{classequivringfaciqed} tells us that
\begin{align*}
L_{1} &:=\{[x+ 0 \, \xi]\,:\, 0\leq x< t \, N_{\xi}(c+ d \, \xi)\} \mbox{ and}\\
L_{2}&:=\{[0+y\xi]\,:\, 0\leq y<t\}
\end{align*} 
are subgroups of $\Z[\xi]/\langle\eta\rangle$ with
minimum distance $1$. 
\end{example} 

Our next result describes how to find additive subgroups that lead to a minimum distance $>1$.
\begin{theorem}\label{theosetpart}
Let $t=\gcd(a,b)$ and let 
\[
\eta=a+b\xi=t(m+n\xi)\in \Z[\xi]\setminus\{0\}.
\]
\begin{enumerate}
\item[i)] If $t=1$ and $N_{\xi}(\eta)=c \, d$ is a composite number, then 
\begin{equation}\label{subggcd1}
H_{1}=\{[x]_{\eta}\in\Z[\xi]/\langle\eta\rangle\,:\, x \in \{0,c,\ldots,(d-1) \, c\}\}  
\end{equation} 
is a subgroup of $\Z[\xi]/\langle\eta\rangle$ with minimum Euclidean distance $c$. 

The cosets of $H_1$ are $y+H_1$, with $y\in\{0,1,\ldots,c-1\}$. They correspond to  
\[
\mathcal{A}_{\eta}^{(0)}, \mathcal{A}_{\eta}^{(1)},\ldots,\mathcal{A}_{\eta}^{\left(\frac{N_{\xi}(\eta)}{|H_{1}|}-1 \right)},
\]
each with $|H_{1}|$ elements, whose minimum squared Euclidean distance is $c$.
\item[ii)] If $t = c \, d>1 $ for some $c,d\in \N$, then 
\begin{multline}\label{subg}
H_{2}= \left\{[x+ y \, \xi]_{\eta} \in\Z[\xi]/\langle\eta\rangle \,: \right.\\
\left. x \in \{0,c,\ldots, (d \, N_{\xi}(m+n\xi)-1) \, c \} \right.\\
\left. \mbox{ and } y \in \{0,c,\ldots,(d-1) \, c\}\right\}
\end{multline} 
is a subgroup of $\Z[\xi]/\langle\eta\rangle$ with minimum Euclidean distance $c$. The cosets of $H_2$ are $(u+v\rho)+H_2$ with $u,v\in\{0,1,\ldots,c-1\}$. They correspond to 
\[
\mathcal{A}_{\eta}^{(0)}, \mathcal{A}_{\eta}^{(1)},\ldots,\mathcal{A}_{\eta}^{\left(\frac{N_{\xi}(\eta)}{|H_{2}|}-1 \right)},
\]
each with $|H_{2}|$ elements, whose minimum Euclidean distance is $c$.
\end{enumerate}
\end{theorem}
\begin{IEEEproof}
To verify the first assertion, we let $\alpha_{1},\alpha_{2}\in H_{1}$ and infer $\alpha_{1}=x_{1}$ and $\alpha_{2}=x_{2}$ for some $x_{1},x_{2}\in\{0,c,\ldots,
(d-1) \, c\}$. By Theorem \ref{classequivringfaciqed} and since $x_{1}-x_{2}$ is a multiple of $c$, we have $\alpha_{1}-\alpha_{2}=x_{1}-x_{2}\in H_{1}$, confirming that the distance of two distinct elements of $H_{1}$ is $\geq c$.

For the second assertion, letting $\alpha_{1},\alpha_{2}\in H_{2}$, we write $\alpha_{1}=x_{1}+y_{1}\xi$ and $\alpha_{2}=x_{2}+y_{2}\xi$ for some 
\begin{align*}
& x_{1},x_{2}\in\{0,c,\ldots,(d \, N_{\xi}(m+n\xi)-1) \, c\} \mbox{ and}\\ 
& y_{1},y_{2}\in\{0,c,\ldots, (d-1)c\}.
\end{align*}
By Theorem \ref{classequivringfaciqed} and since both $x_{1}-x_{2}$ and $y_{1}-y_{2}$ are multiples of $c$, we have 
\[
\alpha_{1}-\alpha_{2}=(x_{1}-x_{2})+(y_{1}-y_{2})\xi\in H_{2}.
\]
The distance of two distinct elements of $H_{2}$ is, therefore, $\geq c$. 

Since $\alpha\equiv \mu_{\eta}(\alpha)\Mod{\eta}$ for every $\alpha\in \mathcal{R}_{\eta}$, the cosets of $\mathcal{A}_{\eta}^{(0)}$ have minimum distance $c$. 
\end{IEEEproof}

We state two corollaries.
\begin{corollary}
Let $\eta$ be a primitive quadratic integer. The ring $\mathcal{A}_{\eta}$ of size $N_{\xi}(\eta)=c_{1}c_{2} \cdots c_{s}$ can be recursively partitioned as follows.
\begin{enumerate}
    \item Partition $\mathcal{A}_{\eta}$ into $c_{1}$ subsets of minimum squared Euclidean distance $c_{1}$.
    \item Partition each of the $c_1$ subsets into $c_{2}$ subsets of minimum squared Euclidean distance $c_{1}c_{2}$.
    \item Continue the process until each of the $c_{s-2}$ subsets is partitioned into $c_{s-1}$ subsets of minimum squared Euclidean distance $c_{1}c_{2} \cdots c_{s-1}$.
\end{enumerate}
\end{corollary}

\begin{corollary}
Let $\eta=a+b\xi=t(m+n\xi)$, with $t=\gcd(a,b)=c_{1}c_{2}\cdots c_{s}>1$, be a non-primitive quadratic integer. The ring $\mathcal{A}_{\eta}$ of size $N_{\xi}(\eta)=t^{2}N_{\xi}(m+n\xi)$ can be recursively partitioned in the following manner. 
\begin{enumerate}
    \item Partition $\mathcal{A}_{\eta}$ into $c_{1}^2$ subsets of minimum Euclidean distance $c_{1}$.
    \item Partition each of the $c_1^2$ subsets into $c_{2}^2$ subsets of minimum Euclidean distance $c_{1}c_{2}$.
    \item Continue the process until each of the $c_{s-2}^{2}$ subsets is partitioned into $c_{s-1}^2$ subsets of minimum Euclidean distance $c_{1}c_{2} \cdots c_{s-1}$.
\end{enumerate}
\end{corollary}

\section{Concluding Remark}\label{sec:conclu}
One can use an integer $\eta$ to construct signal constellations and complex-valued codes over an IQED by considering the sets $\mathcal{R}_{\eta}$ and $\mathcal{A}_{\eta}$ as code alphabets. Employing $\mathcal{A}_{\eta}$ as a code alphabet provides notable technical benefits for coding over signal constellations. We get a smaller average energy that improves signal efficiency. 

In our treatment, we let $R_{\eta}$ be either $\mathcal{R}_{\eta}$ or $\mathcal{A}_{\eta}$. Both are sets of elements in the quotient ring $\Z[\xi]/\langle \eta\rangle$. We can use $R_{\eta}$ with $N_{\xi}(\eta)$ elements as the underlying alphabet set. A code is a nonempty set $C \subseteq R_{\eta}^{n}$. The elements in $C$ are said to be its \emph{codewords}. A \emph{linear code} $C$ of length $n$ over $R_{\eta}$ is a free submodule of $R_{\eta}^{n}$.

Since $R_{\eta}$ and $R_{\eta}^{n}$ are Abelian groups, we say that $C$ is a \emph{group code} if it is a subgroup of $R_{\eta}^{n}$. Equivalently, $\mathbf{c}, \mathbf{c}' \in C$ implies that $\mathbf{c} - \mathbf{c}' \in C$. When $R_{\eta}$ is a finite field, that is, when $R_{\eta}^{n}$ is a \emph{vector space} of dimension $n$ over $R_{\eta}$, then a linear code $C$ is a subspace of $R_{\eta}^{n}$. We call $C$ an $(n,k)$ code if $C$ has exactly $|R_{\eta}|^{k}$ codewords. The recent construction of codes using primitive prime elements in an IQED in \cite{NobregaNeto2001} is a special case of our more general treatment here. 

As an immediate follow-up, one may consider generalizing the construction of one error-correcting code (OEC) over a quotient field  to a quotient ring of an IQED. 

The dual codes and self-dual codes for codes over the quotient ring of Gaussian and Eisenstein integers  were studied in \cite{Matsui2023}. One can extend to self-dual code over the quotient ring of an IQED as follows. Let $C$ be a $k$-dimensional linear code over finite ring $R_{\eta}$. The dual code of a linear code $C$ is
\begin{equation}
C^{\perp}=\left\{\boldsymbol{v}\in R_{\eta}^{n}\;:\;\langle \boldsymbol{v},\boldsymbol{u}\rangle=0,\;\forall \boldsymbol{u}\in C \right\}.
\end{equation}
In other words, $C^{\perp}$ is the orthogonal free submodule to $C$, with respect to the standard inner product. The submodule $C^{\perp}$ is the set of solutions of a homogeneous system of linear equations of rank $k$ in $n$ unknowns. Hence, the dual code $C^{\perp}$ is a $(n-k)$-dimensional
linear code and length $n$ over $R_{\eta}$. If $H$ is a $(n-k)\times n$ check matrix for a $k$-dimensional linear code $C$, then $H$ is a generator matrix for $C^{\perp}$. Likewise, if $G$ is a generator matrix for $C$, then $G$ is a check matrix for $C^{\perp}$. If $C^{\perp}=C$, then we say that $C$ is \textit{self-dual}. 

Furthermore, one may can construct a $\Z[\xi]$-lattice via construction A based on the linear code $C\subset R_{\eta}^{n}$ as an extension of the lattice based on the linear code $C\subset R_{\gamma}^{n}$ in \cite{Sadeghi2024}. The linear codes over the quotient ring of an IQED may be also useful for space–time codes from sum-rank codes discussed in \cite{Shehadeh2022}.

By Theorems \ref{jhjpsikuiqed} and \ref{isomenkripeiqed} as well as the CRT on ring, for primitive quadratic integers $\eta=\beta^{r}\psi_{1}^{r_{1}}\psi_{2}^{r_{2}}\cdots\psi_{k}^{r_{k}} $ with $r\in\{0,1\}$ and integers $r_{k}\geq 0$, we have the isomorphisms
\begin{align}\label{isoint1}
	\Z[\xi]/\langle \eta\rangle &\cong\Z[\xi]/\langle \psi_{1}^{r_{1}}\rangle \times \cdots \times \Z[\xi]/\langle\psi_{k}^{r_{k}}\rangle \notag \\
	\mbox{and } \Z_{N_{\xi}(\eta)}&\cong \Z_{q_{1}^{r_{1}}}\times \cdots \times \Z_{q_{k}^{r_{k}}} 
\end{align} if $r=0$, and
\begin{align}\label{isoint2}
	\Z[\xi]/\langle \eta\rangle &\cong \Z[\xi]/\langle \beta \rangle\times \Z[\xi]/\langle \psi_{1}^{r_{1}}\rangle \times \cdots \times \Z[\xi]/\langle\psi_{k}^{r_{k}}\rangle \notag \\ 
	\mbox{and } \Z_{N_{\xi}(\eta)}&\cong \Z_{\ell}\times\Z_{q_{1}^{r_{1}}}\times \cdots \times \Z_{q_{k}^{r_{k}}} 
\end{align} if $r=1$,
where $\ell=N_{\xi}(\beta)$ and $q_{i}=N_{\xi}(\psi_{i})$ denote ramified prime and split primes, respectively. Isomorphisms \eqref{isoint1} and \eqref{isoint2} may be useful in constructing signal constellations $\mathcal{A}_{\eta}$.

In this work, we partition a given quotient ring in IQED based on its additive subgroups. Our approach forms a powerful technique that relies on the properties of integers to design efficient and robust coding schemes. These schemes can be applied in various communication systems to improve error correction and signal representation. It is
natural to extend our proposed set partitioning methods to a quotient ring of the other four imaginary quadratic unique factorization domains $\Z[\xi]$ for $\xi$ in the set
\[
\left\{\frac{-1+\sqrt{19} \, i}{2},\frac{-1+\sqrt{43} \, i}{2},\frac{-1+\sqrt{67} \, i}{2},\frac{-1+\sqrt{163} \, i}{2}\right\}.
\]
Since the rings do not have a division algorithm due to them being non Euclidean domains \cite{Stark1967}, further structural investigation is needed.  

\appendices

\section{Proof of Theorem \ref{jhjpsikuiqed}}
Let $\eta :=a+b\xi$, with $\gcd(a,b)=1$, have the prime decomposition 
\begin{equation*}
	\eta=u\beta^{r} \, \psi_{1}^{r_{1}} \, \cdots \, \psi_{m}^{r_{m}} \, \overbar{\psi_{1}}^{r'_{1}} \, \cdots \, \overbar{\psi}_{n}^{r'_{n}} \, p_{1}^{t_{1}} \, \cdots \, p_{k}^{t_{k}}
\end{equation*}
with $u$ being a unit in $\Z[\xi]$. Let $\eta$ be divisible by $\beta^{r}$ for $r \geq 2$ or divisible by prime integers $p^{t}$, where $p$ is an inert prime and $t\in \N$. If $\beta^{r}$, for $r\geq 2$, divides $\eta$, then $\eta = \beta^{r} \, \theta$ for some $\theta\in \Z[\xi]$. Since $\beta^{2s}\sim N_{\xi}(\beta)^s$ with $s\in \N$ and $N_{\xi}(\beta)=\ell$ is a ramified prime, we have 
\begin{align*}
\eta = \beta^{r} \, \theta &\sim N_{\xi}(\beta)^{s} \, \theta \mbox{ for } r=2s \mbox{ and }\\
\eta=\beta^{r} \, \theta &\sim N_{\xi}(\beta)^{s} \, \beta \, \theta \mbox{ for } r=2s+1.
\end{align*} 
Thus, $\gcd(a,b)\geq N_{\xi}(\beta)^{s}=\ell^{s}> 1$, which is absurd since $\gcd(a,b)=1$.

If $\eta$ is divisible by prime integers $p^{t}$, with $p$ being an inert prime and $t\in \N$, then $\eta= p^{t} \, \theta$ for some $\theta\in\Z[\xi]$. This implies $\gcd(a,b) \geq p^{t}>1$, which is a contradiction. It is impossible that $\eta$ is of the form \begin{equation*}
	u\beta^{r} \, \psi_{1}^{r_{1}} \, \cdots \, \psi_{m}^{r_{m}} \, \overbar{\psi_{1}}^{r'_{1}} \, \cdots \,  \overbar{\psi}_{n}^{r'_{n}},
\end{equation*}
with $r\in\{0,1\}$ and $r_{i}$, $r'_{j}$, $m$, $n$ being nonnegative integers, since $q_{i}= \psi_{i} \, \overbar{\psi_{i}}$ implies $\gcd(a,b) \geq q_{i}> 1$. Thus, $\eta$ must be of the form $u\beta^{r} \, \psi_{1}^{r_{1}} \, \cdots \, \psi_{m}^{r_{m}}$, with $u$ a unit in $\Z[\xi]$, $r\in\{0,1\}$, and $r_{i}$ and $m$ being nonnegative integers.

Conversely, let $\eta \sim \beta^{r}\psi_{1}^{r_{1}}\cdots \psi_{m}^{r_{m}}$, with $r\in\{0,1\}$, $r_{i}$ and $m$ being nonnegative integers and, for each $i$, $N_{\rho}(\psi_i)=q_i$ is a split prime such that $q_i\neq q_j$ whenever $i \neq j$. Then $\eta=u\beta^{r}\psi_{1}^{r_{1}}\cdots \psi_{m}^{r_{m}}$ for some unit $u$. If $\gcd(a,b)=t>1$, then there exists a prime integer $d$ that divides $t$. 
Since $\eta =u\beta^{r}\psi_{1}^{r_{1}}\cdots \psi_{m}^{r_{m}}$, we obtain
\begin{equation}\label{normprimitive}
   N_{\rho}(\eta)=\eta\overline{\eta}=\ell^{r}q_{1}^{r_{1}}\cdots q_{m}^{r_{m}},
\end{equation}
with $\ell$ being a ramified prime in $\{2,3,5,7,11\}$. Since $d\mid t$ and $t\mid \eta$, we have $d\mid \eta$. 
By \eqref{normprimitive}, we must have either $d=\ell$ or $d=q_{i}$ for some $i\in\{1,2,\ldots,m\}$. 
Hence, either $\ell\mid \eta$ or $q_{i}\mid \eta$. Now, since $\ell=\beta\overline{\beta}\sim \beta^{2}$ and $q_{i}=\psi_{i}\overline{\psi_{i}}$, we deduce that either $\beta^{2}\mid \eta$ or $\psi_{i}\overline{\psi_{i}}\mid \eta$. 
In both cases, we reach a contradiction to the uniqueness of factorization.

\section{Proof of Theorem \ref{classequivringfaciqed}}

We know that 
$[x+y\xi]_{\eta}=[x'+y'\,\xi]_{\eta} $ if and only if $(x'-x)+(y'-y)\xi \in \langle \eta\rangle$. By Lemma \ref{elemidealED} and computing in modulo $t \, N_{\xi}(m+n\xi)$, we have
\begin{align}0\equiv
\begin{cases}
m(x'-x)+n(y'-y)  &\mbox{ if $\xi=\xi_{1}$, } \label{eqr1a}\\
m(x'-x)+2n(y'-y)  &\mbox{ if $\xi=\xi_{2}$, } \\
(m-n)(x'-x)+n(y'-y)  &\mbox{ if $\xi=\xi_{3}$, }\\	
(m-n)(x'-x)+2n(y'-y)  & \mbox{ if $\xi=\xi_{7}$,}\\	
(m-n)(x'-x)+3n(y'-y) & \mbox{ if $\xi=\xi_{11}$, }\\		
\end{cases}
\end{align}
and 
\begin{equation}\label{eqr2a}
m(y'-y)-n(x'-x) \equiv 0.
\end{equation}
Eliminating $x'-x$, we arrive at 
\begin{equation*}
(y'-y) \, N_{\xi}(m+n\xi)\equiv 0\Mod{t \, N_{\xi}(m+n\xi)},
\end{equation*} 
forcing $y'\equiv y\Mod{t}$.

We know from (\ref{eqr2a}) that 
\begin{equation}\label{eqr3}
n(x'-x)\equiv  m(y'-y)\Mod{t \, N_{\xi}(m+n\xi)}. 
\end{equation}
Subtracting (\ref{eqr2a}) from (\ref{eqr1a}) yields 
\begin{multline}\label{eqr4}
 (m+n)(x'-x)\\\equiv\begin{cases}
 	(n-m)(y-y')\Mod{tN_{\xi_{1}}(m+n\xi_{1})},\\
 	 (2n-m)(y-y')\Mod{tN_{\xi_{2}}(m+n\xi_{2})}.\\
 \end{cases} \\
 m(x'-x)\equiv \begin{cases}
 	(n-m)(y-y')\Mod{tN_{\xi_{3}}(m+n\xi_{3})},\\
 	(2n-m)(y-y')\Mod{tN_{\xi_{7}}(m+n\xi_{7})},\\
 	(3n-m)(y-y')\Mod{tN_{\xi_{11}}(m+n\xi_{11})}.
 \end{cases}
\end{multline} 
Let $0\leq x'<t \, N_{\xi}(m+n\xi)$ and $0\leq y'<t$. Since $0\leq y'<t$ and $y'\equiv y\Mod{t}$, we get $y'=y\Mod{t}$. 
If $\gcd(n,t)=1$, then $\gcd(n,t \, N_{\xi}(m+n\xi))=1$ due to $\gcd(n,N_{\xi}(m+n\xi))=1$ by Lemma \ref{primitiverelprime}. 
By (\ref{eqr3}),\[x' \equiv x-mn^{-1}(y-y')\Mod{t \, N_{\xi}(m+n\xi)}.\] Since $0\leq x'<t \, N_{\xi}(m+n\xi)$, we have 
\begin{align*}
x'&=x-mn^{-1}(y-y')\Mod{t \, N_{\xi}(m+n\xi)}.
\end{align*}
If $\gcd(m+n,t \, N_{\xi}(m+n\xi))=1$ for $\xi\in\{\xi_{1},\xi_{2}\}$
and $\gcd(m,t \, N_{\xi}(m+n\xi))=1$ for $\xi\in\{\xi_{3},\xi_{7},\xi_{11}\}$, then
by (\ref{eqr4}),
\begin{equation*}
x'\equiv \begin{cases}
	(m+n)^{-1}(n-m)(y-y')\Mod{t \, N_{\xi}(m+n\xi_{1})},\\
	(m+n)^{-1}(2n-m)(y-y')\Mod{t \, N_{\xi}(m+n\xi_{2})},\\
	(m^{-1}n-1)(y-y')\Mod{t \, N_{\xi}(m+n\xi_{3})},\\
	(2m^{-1}n-1)(y-y')\Mod{t \, N_{\xi}(m+n \, \xi_{7})},\\
(3m^{-1}n-1)(y-y')\Mod{t \, N_{\xi}(m+n \, \xi_{11})}.
\end{cases}
\end{equation*}
Since $0\leq x'<t \, N_{\xi}(m+n\xi)$, we have $x'=$
\begin{equation*}
\begin{cases}
	x+(m+n)^{-1}(n-m)(y-y')\Mod{t \, N_{\xi}(m+n\xi_{1})},\\
	x+(m+n)^{-1}(2n-m)(y-y')\Mod{t \, N_{\xi}(m+n\xi_{2})},\\
	x+(m^{-1}n-1)(y-y')\Mod{t \, N_{\xi}(m+n\xi_{3})},\\
	x+(2m^{-1}n-1)(y-y')\Mod{t \, N_{\xi}(m+n \, \xi_{7})},\\
	x+(3m^{-1}n-1)(y-y')\Mod{t \, N_{\xi}(m+n \, \xi_{11})}.
\end{cases}   
\end{equation*}

\bibliographystyle{ieeetr}

\begin{IEEEbiographynophoto}
{Abdul Hadi} received the B.Sc.
degree in mathematics from Universitas Riau, Indonesia, in 2011. Then obtained M.Sc. and Ph.D degree in mathematics from Universitas Gadjah Mada, Indonesia, in 2014 and 2026, respectively. 

He is a Lecturer with the Department of Mathematics at Universitas Riau. His research interests include algebra, number theory, module theory, ring theory, and their applications in coding theory and cryptography.
\end{IEEEbiographynophoto}

\begin{IEEEbiographynophoto}
{Uha Isnaini} received the B.Sc. and the M.Sc. degrees in mathematics from Universitas Gadjah Mada, Yogyakarta, in 2012 and 2014, respectively. He obtained the Ph.D. degree in mathematics from National Institute of Education, Nanyang Technological University, Singapore, in 2020. 

Since 2015, he has been an Assistant Professor with the Department of Mathematics at Universitas Gadjah Mada. He is interested in algebra, number theory, module theory, ring theory, cryptography, and coding theory.
\end{IEEEbiographynophoto}

\begin{IEEEbiographynophoto}
{Indah Emilia Wijayanti} received the B.Sc. and M.Sc. degrees in mathematics from Universitas Gadjah Mada, Yogyakarta, in 1993 and 1998, respectively. She obtained the Ph.D. degree in mathematics from Heinrich Heine University, Duesseldorf, Germany, in 2006. 

Since 2020, she has been a Professor of mathematics at Universitas Gadjah Mada. Her research interests include ring theory, module theory, co-module theory, coding theory and cryptography.
\end{IEEEbiographynophoto}

\begin{IEEEbiographynophoto}
{Martianus Frederic Ezerman} (Senior Member, IEEE) received the B.A. in philosophy and B.Sc. in mathematics double degree in 2005 and the M.Sc. degree in mathematics in 2007, all from Ateneo de Manila University, Philippines. He obtained the Ph.D. degree in mathematical sciences from Nanyang Technological University (NTU), Singapore, in 2011.

He is currently a Senior Lecturer at NTU and serves as the co-founding director of PQStation. The company, a spin-off of NTU through the NTUitive incubation process, provides solutions and services for safe and timely migration to post-quantum cryptography. His research interests include coding theory, cryptography, holographic data representations, and quantum information theory.
\end{IEEEbiographynophoto}
\vfill
\end{document}